\documentclass[twocolumn]{revtex4-2}
\usepackage[utf8]{inputenc}

\usepackage{amsmath}
\usepackage{mathtools}
\usepackage{hyperref}
\usepackage{graphicx}
\usepackage{physics}
\usepackage{bbm}
\usepackage{url}
\usepackage{xcolor}
\hypersetup{
	colorlinks = true,
	linkcolor  = blue,
	citecolor  = blue,
	urlcolor   = blue,
}

\usepackage[normalem]{ulem}

\usepackage{lineno}

\graphicspath{{Figures/}}

\DeclareMathOperator{\sinc}{Sinc}
\begin{document}
\title{Longitudinal coherence, photon statististics and non-classical correlation of SPDC bi-photons}
\author{N.~Samantaray}
\email{Email: nigam.samantaray@uniba.it}
\affiliation{Department of physics, University of Bari, 70125, Italy}
\date{\today}
\begin{abstract}
I have studied coherence of SPDC bi-photons at different plane of propagation away from far-field plane of lens using field propagation approach. In this situation, before any measurements is performed, signal photon propagates from the reference plane of its origin to the far-field plane, whereas its twin idler photon propagates further away from it. With proper normalization of the bi-photon state, I have calculated all statistical quantities including intensity-intensity correlation function. Furthermore, I have also calculated a quantifier of photon number non-classical correlation, known as, noise reduction factor in this context and demonstrated how it gets affected as the propagation distance increases.This approach paves a way to calculate Photon statistics without normal ordering of Bosonic operators. It is found that non-classical correlation deteriorates as propagation distance increases and it is retained up to 100 cm before becoming classical. This work may be useful for both futuristic 3D quantum imaging  applications with enhanced signal to noise ratio and shot noise enhanced sensitivity.

\end{abstract}
\maketitle
\section{Introduction}
Correlated imaging, using classical states such as split thermal (-chaotic light), has been shown to be an useful technique for getting better signal to noise ratio compared to standard imaging by intensity correlation measurements \cite{Scala:2019, Gianlorenzo:2022}. This type of correlation is always limited by intrinsic photon noise (shot noise) which is difficult to erase by any known classical methods \cite{Dowling:2008}. Spontaneous parametric down converted (SPDC) states, on the contrary, when photon number correlation is explored, surpass the shot noise limit and provide sub-shot noise (SSN) advantage in various imaging and sensing applications\cite{Berchera:2015,Nigam:2017,Monras:2007,Losero:2018}. The advantage of schemes, that exploit photon number correlation, relies on an experimental measurable parameter, which is variance of the photon number difference of signal and idler normalized to their mean, known as noise reduction factor (NRF)\cite{Brida:2009,Jedrkiewicz:2004,Blanchet:2008,Bondani:2007,Brambilla:2008,Perina:2012,Iskhakov:2016}. This parameter is a quantifier of non-classical correlation as it is associated with negative Glauber Sudarshan P function \cite{Meda:2017}. NRF is only limited by overall system loss in balanced situation and turns classical only when the signal and idler are completely lost to the environment \cite{Samantaray:2021}. \par In SSN imaging schemes up to now, regardless of wide-field approach  where object is imaged in a single acquisition window \cite{Nigam:2017}, or time consuming raster scanning \cite{Sabines:2017}, 2D image is obtained by placing an object on one beam at the far-field plane of lens and then subtracting the correlated noise pattern from the other (reference) in the same plane. The former scheme requires correlation between many spatial modes and the latter focuses on efficient collection of correlated two modes of the SPDC emission using optical fibers. Extending SSN imaging scheme to 3D requires collection of noise pattern from different plane of interest in addition to plane of focus (far field).
\par Intensity correlation from different plane of interest, away from the far field plane, is used to reconstruct 3D image as seen in Correlated Plenoptic Imaging (CPI)\cite{DiffractionPI:2017,Pepe:2016,Gianlorenzo2:2023}. 
Most of the CPI research works up to now consider object illuminated by split thermal light, which are shot-noise limited \cite{Gianlorenzo1:2022,Meda:2017}. Secondly, the intensity correlation advantage obtained from CPI using such resources, usually, does not much rely on the transverse coherence \cite{Scala:2019,Lena:2020}. Only classical intensity-intensity correlation of SPDC bi-photons has been theoretically explored so far in the CPI contexts \cite{Entangled:2016}. Therefore, investigating the possibility of using photon number correlation of SPDC photons, in the context of CPI, is quite intriguing. Combining the noise reduction technique with the information about longitudinal coherence may serve as a useful technique for quantum inspired 3D imaging applications in the future. An experimental proposal is already made in this direction with reported non-classical photon noise feature in the CPI configuration \cite{NRFCPI:2020}. Nevertheless, quantitatively, how much de-focusing the proposed CPI configuration can withstand, with non-classical feature, is not estimated so far. \par Other fundamental concern in the general contexts is: "How different is the intensity-intensity correlation with respect to photon number correlation?" is still not very clear. The former is seen in both split thermal and SPDC beams, and the latter is realized in SPDC state  after implementation of appropriate experimental conditions \cite{Brida:2008}. Furthermore, "Is it possible to switch to photon number correlation from intensity correlation and what role transverse correlation plays? ” and "How these correlations get affected by the propagation distance away from the far field plane and size of the detectors that collect the correlated photons?" are yet to be explored. Another noted difference is the mathematical forms of the SPDC state \cite{BiphotonT:2022,Bjork:2004,Saleh:2000,Ayman:2004} used for obtaining the two types of correlations; the former usually considers delocalization of fixed single photon state without vacuum and the latter makes use of superposition of photon number states. Therefore, such non-trivial correspondence between CPI and the SSN imaging frameworks in the above fundamental context should be well established and understood before conceiving any idea to merge them together for applications. It is paramount to mention that not a single work has produced any combined result, so far, with clarity.
\par In this letter, aforementioned points will be addressed by a quantum model considering a mathematical structure of the SPDC bi-photon state that correctly provides both photon number and intensity-intensity correlations. Quantitative analysis will also be made about longitudinal coherence, photon statistics and non-classical correlation with controllable parameters of interest in a simple, but experimentally viable setup. This paper is organized as follows: section II deals with field propagation and the intensity statistics of the propagating fields, detailed analysis of longitudinal coherence, photon statistics and non classical correlation is carried in section III and the paper is concluded in section IV.
\section{Field propagation and intensity measurements}
\begin{figure}[htb]
	\centering
	\includegraphics[width=\linewidth]{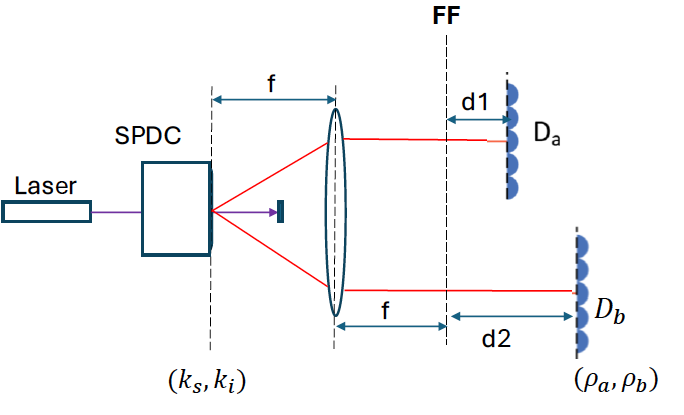}
	\caption{Propagation of SPDC bi-photons from the exit face of the crystal to the detection planes.}
	\label{scheme}
\end{figure}

SPDC bi-photon propagation is shown in the Fig.\ref{scheme}, where signal and idler propagate an arbitrary distance of d1 and d2 from the far filed (FF) plane respectively before both are collected by two disjoint ideal detectors. 
Detection loss is not considered in this formalism because principal aim here is to investigate the variation of NRF with the collection loss due to finite detection size as the photon propagates away from the far-field. So, unless and otherwise mentioned, ideal detection efficiency $\eta_{Det}=1$ is considered throughout the paper. The total propagation can be split in three parts: Free space propagation from the exit face of the crystal to the back principal plane of the lens, through the lens of focal length f, and again free space propagation from the front principal plane of the lens to the the detection plane; each propagation has a corresponding propagator \cite{Shih:2018}. In the field propagation approach, the effective electric field observable at the signal/idler detection plane is
\begin{equation}\label{EF}
    \hat{E}\left(\rho_{j}\right)=\int d k_{j} g\left(\rho_{j},k_{j}\right)\hat{a}_{k_{j}},
\end{equation}
where $\hat{a}_{k_{j}}$  is an annihilation operator at the exit face of the crystal, $j=a,b$ ; $g\left(\rho_{a},k_{a}\right)$ is the effective propagator on arm "a" and $g\left(\rho_{b},k_{b}\right)$ is the effective propagator on arm "b" whose expressions are the following (see Appendix \ref{SII} for details):
\begin{eqnarray}
g\left(\rho_{a,b},k_{a,b}\right)&=&\sqrt{\frac{f}{2\pi d_{1,2}}}e^{ik\left(2f+d_{1,2}\right)}\nonumber\\ && \times\exp\left[\frac{if^{2}}{2kd_{1,2}}\times\left(k_{a,b}-\frac{k\rho_{a,b}}{f}\right)^{2}\right],
\end{eqnarray}
$k_{j}$ and $\rho_{j}$ being the transverse momentum and transverse position coordinates of electric field observables respectively, and $k=\frac{2\pi}{\lambda}$ is the magnitude of the field along the longitudinal direction. \par I propose a normalized SPDC bi-photon state of the following form at the exit face of the crystal
\begin{equation}\label{SPDC}
\vert\Psi\rangle_{1,2} = N_{\epsilon}\left(\vert 0,0\rangle_{1,2} +\epsilon\vert \Phi\rangle_{1,2}\right),
\end{equation}
where $\vert \Phi\rangle_{1,2}=N'\int\int dk_{s}dk_{i}\Phi\left(k_{s},k_{i}\right)\vert 1_{ks}, 1_{ki}\rangle$ is the standard bi-photon state often referred in the literature without the vacuum part \cite{Entangled:2016,BiphotonT:2022,Rubin:1996}, $\Phi\left(k_{s},k_{i}\right)$ is the bi-photon amplitude, $k_{s}$ and $k_{i}$ being 1-D transverse wave vectors (momenta) of signal and idler photon respectively; $N_{\epsilon}$, $N'$ are normalization constants, and $\epsilon$ is the production rate of bi-photons. The bi-photon state, without vacuum component, is a continuous superposition of transverse momenta of respective signal and idler single photon states. Since there are only two photons in the state, i.e, one for signal and the other for the Idler, the superposition can be attributed to their transverse momenta delocalization or distribution profile \cite{Barnett:2002}. Although, this type of superposition state, in contract to continuous state such as position or momentum, is considered \cite{NicolaTreps:2020, Rossi:2009}, the photon statistics at near field, far field and beyond the far field plane for such states has not been obtained so far. \par
\begin{figure}[htb]
	\centering
	\includegraphics[width=0.8\linewidth]{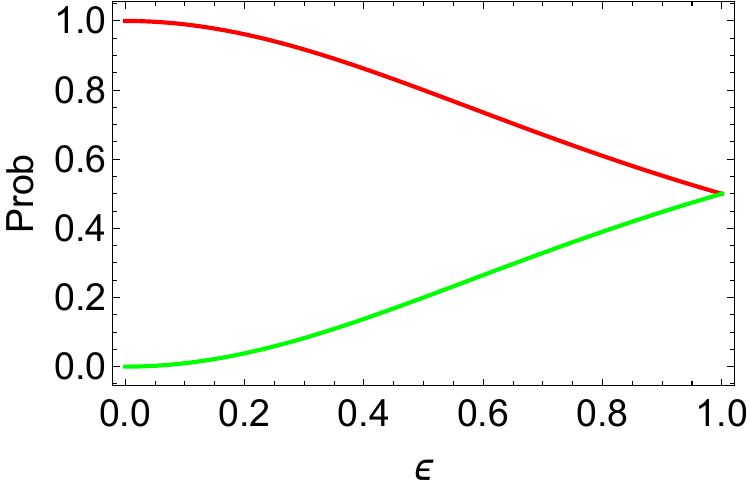}
    \caption{Success probability of getting no photons (red) and two correlated single photons (green) as a function of bi-photon production rate}
	\label{Probability}
\end{figure}

 Normalization constant, $N'$, can be obtained by normalizing the total transverse distribution of bi-photons (See Appendix \ref{SI} for details).
Similarly, $N_{\epsilon}$ can be obtained from the total state normalization condition $\langle\Psi\vert\Psi\rangle_{1,2}=1$ with $\langle 0,0\vert\Phi\rangle=0$. Many works, up to now, ignore the vacuum component and show intensity correlation between correlated photons\cite{Entangled:2016,BiphotonT:2022,Rubin:1996}. Bi-photon state from SPDC emission provides SSN advantage over coherent and thermal in quantum imaging and sensing protocols due to its perfect photon number correlation\cite{Meda1:2014,Noi:2020}. It can be easily checked that state in Eq.\ref{SPDC} without vacuum is clearly separable in the photon number basis and the total state will become a bi-partite entangled state \cite{Berchera:2015}. Both the normalization constants are found to be $N'=2\sqrt{\frac{\sqrt{AB}}{\pi}}$ and $N_{\epsilon}=\frac{1}{\sqrt{1+\epsilon^{2}}}$ (See Appendix \ref{SI} for details). Probability of obtaining no photons and two single photons are $Prob_{0,0}=\frac{1}{1+\epsilon^{2}}$ and $Prob_{1,1}=\frac{\epsilon^{2}}{1+\epsilon^{2}}$ respectively, so that the total adds-up to normalize the photon number distribution. The probabilities are plotted in Fig.\ref{Probability} which are in perfect agreement with theory \cite{Multiplexed:2022}. With these changes, Eq.\ref{SPDC} can be rewritten as follows:
\begin{eqnarray}\label{SPDC1}
\vert\psi\rangle_{1,2} &=& N_{\epsilon}\vert 0,0\rangle \nonumber \\ && +\epsilon N\int\int dk_{s}dk_{i}\Phi\left(k_{s},k_{i}\right)\vert 1_{ks}, 1_{ki}\rangle,
\end{eqnarray}
where $N=N'N_{\epsilon}=2 \sqrt{\frac{\sqrt{A B}}{\pi\left(\epsilon^2+1\right)}}$. Eq.\ref{SPDC1} serves as the principal equation in the calculation of relevant statistical average quantities needed to establish the non-classical photon number correlation between SPDC bi-photons. \par The bi-photon amplitude is expressed as \cite{Vatsal:2022, phdthesis}
\begin{equation}
\Phi\left(k_{s},k_{i}\right) = \exp\left(-A(k_{s}+k_{i})^{2}\right)\sinc\left(L\Delta k_{z}\right), 
\end{equation}
where the exponential part corresponds to the contribution from transverse wave vector mismatch, and the longitudinal wave vector mismatch across the non-linear crystal of length "L", placed along z direction, is contained in the $\sinc$ function. The first exponential part is a Gaussian function of width, $\sigma_{t}=\sqrt{1/A}$, where $A=w^{2}_{p}$, $w_{p}$ being the transverse pump width in the real space. The $\sinc$ function can be approximated to Gaussian under the para-axial approximation, i.e, $\sinc\left(L\Delta k_{z}\right)=\exp\left(-B(k_{s}-k_{i})^{2}\right)$, of width, $\sigma_{l}=\sqrt{1/B}$, where $B=\frac{L}{k_{p}}$, $k_{p}$ being the magnitude of pump wave vector \cite{BiphotonT:2022,Baghdasar:2022}. Clearly the width of both Gaussian are of same dimension of inverse of length. The interplay between width of these two Gaussian functions determines the momentum (transverse wave vector) correlation between the generated photon pairs in the near field or position correlation in the far field. For instance, for a plane wave pump of zero width in Fourier space, $\sigma_{t}=0$ or infinite width in real space, $w_{p}=\infty$, the dominating contribution comes from the first function which becomes a delta function $\delta(k_{s}+k_{i})$ representing perfect correlation between signal and idler transverse momenta. The bi-photon amplitude can be re-written in  Gaussian form as \cite{WANG:2007}
\begin{equation}
\Phi\left(k_{s},k_{i}\right) = e^{-\left(M^{T}\Theta_{c}^{T} M\right)},
\end{equation} 
where $M^{T}$ is its transpose of matrix $M=\begin{pmatrix}
 k_{s} \\ k_{i}  
\end{pmatrix}$ and $\Theta_{c}^{T} =\begin{pmatrix}
  A+B & A-B \\ A-B &A+B 
\end{pmatrix}$ is the transpose of correlation matrix, $\Theta_{c}$ with Det[$\Theta_{c}$]$>$0.
\par Transverse wave vectors, in the double integral in Eq. \ref{SPDC1}, are often labeled as multiple modes of Bi-photon state \cite{Vatsal:2022} meaning that a single photon can exist at multiple transverse wave vectors like a single photon remains at multiple ports of a cascade beam slitter system; the bi-photon state, for this reason, is called as a multi-mode entangled state as its transverse wave vectors are non separable. In this context, "Why the linear beam splitter like transformation naturally exists in the non-linear process of generating bi-photons ?" is fundamentally interesting. In this multi-mode notion, each transverse wave vector mode is not associated with a Harmonic oscillator unlike quantum optics mode definition that states "Each individual mode is a Harmonic oscillator" \cite{Knight:2004}. Intensity -intensity correlation usually considers the former definition of mode and later definition, as we shall see, is relevant for two/multi mode photon number correlation \cite{TSV:2015,Ivano:2009}.
\par In this work both of the mode definitions of SPDC bi-photon state with their significance are considered for calculating the statistical average quantities relevant for finding longitudinal coherence and noise reduction factor (NRF) away from the far field plane of interest. As noise reduction factor is expressed in terms Fano factor and covariance\cite{phdthesis}, analysis will also be made about these two parameters; Fano factor less than one is an indicator of sub-Poissonian statistics \cite{Berchera:2019}. 
\par
\begin{figure}[htb]
	\centering
	\includegraphics[width= 8cm, height= 3cm]{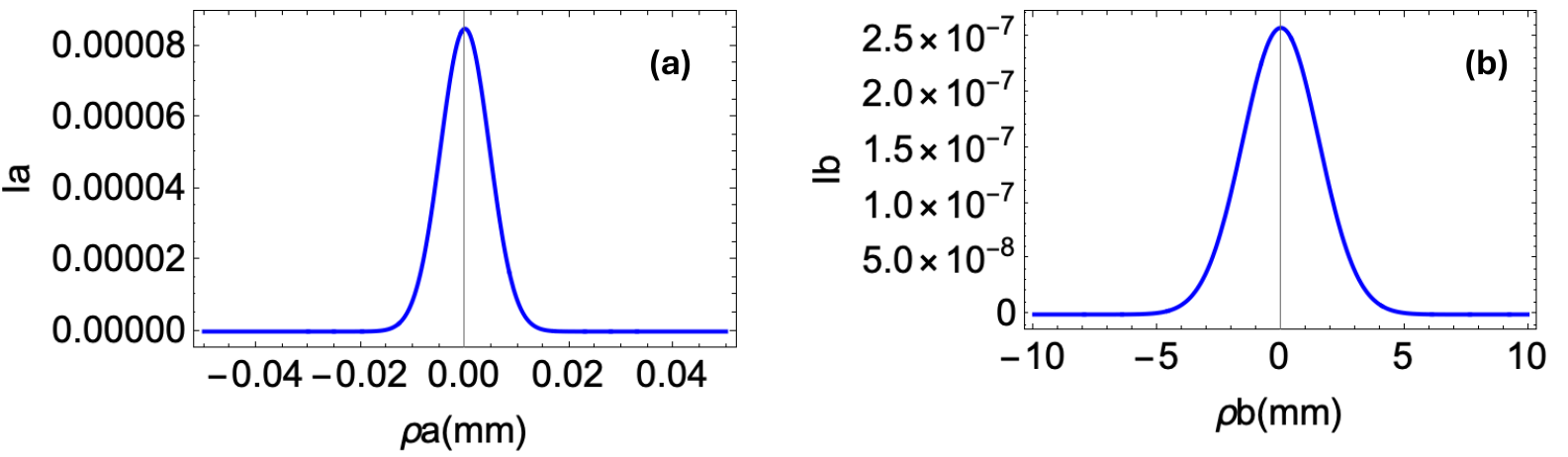}
    \caption{Intensity average distribution for $k_{p}$ evaluated at $\lambda_{p}$=405 nm, $k$ evaluated at $\lambda$=810nm, L=20 $mm$,$w_{p}=0.15 mm$, $\epsilon=0.001$ and $f=5 mm$: a) Far field Intensity distribution at $D_{a}$, $d_{1}\approx 0$, b) Far field intensity distribution at $D_{b}$ placed at a distance of $d_{2}=d=50 mm$ away from the far field plane}
	\label{intensityA/B}
\end{figure}

\begin{figure}[htb]
	\centering
	\includegraphics[width= 8cm, height= 3cm]{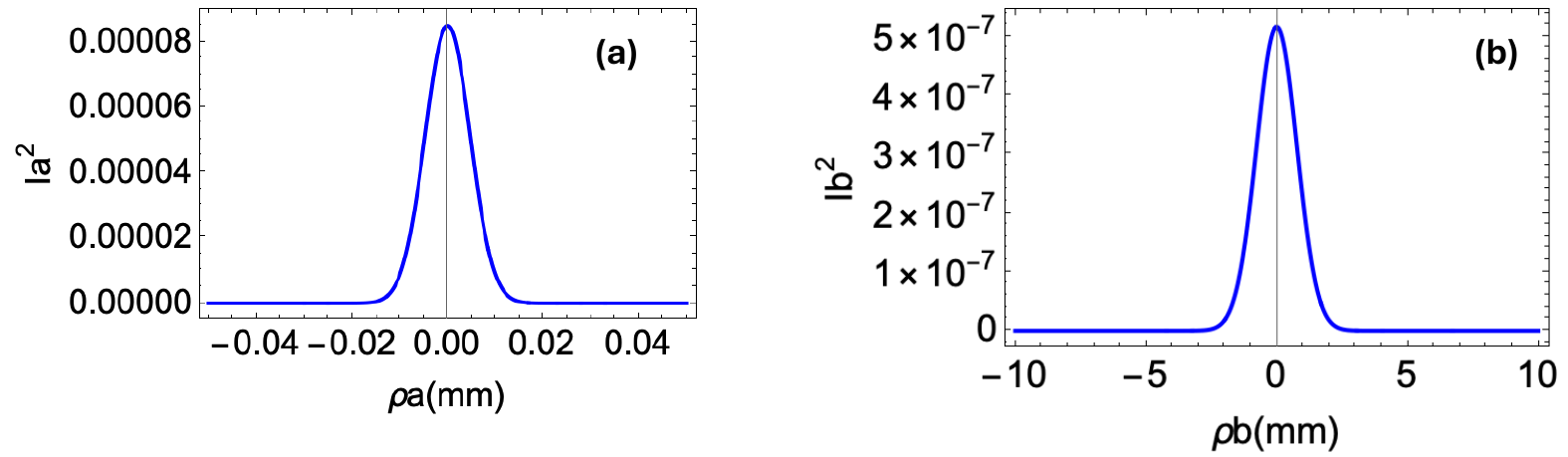}
    \caption{Intensity square average distribution for $k_{p}$ evaluated at $\lambda_{p}$=405 nm, $k$ evaluated at $\lambda$=810nm, $L=20 mm$,$w_{p}=0.15 mm$, $\epsilon=0.001$ and $f=5 mm$: a) Far field distribution at $D_{a}$, $d_{1}\approx 0$, b) Far field distribution at detector $D_{b}$ placed at a distance of $d_{2}=d=50 mm$ away from the far field}
	\label{intensityFig2}
\end{figure}

 Intensity at detector $D_{a,b}$  located at transverse position $\rho_{a,b}$ is expressed as (see Appendix \ref{DV} for details):
\begin{eqnarray}\label{Intensity}
\langle I_{a,b}\rangle &=& \langle\Psi\vert \hat{E}^{\dagger}\left(\rho_{a,b}\right)\hat{E}\left(\rho_{a,b}\right)\vert\Psi\rangle_{1,2} \\ \nonumber 
&=& N^{2}\epsilon^{2}\int dk_{i,s}\left|\int dk_{a,b}g_{a,b}\left(\rho_{a,b},k_{a,b}\right)\Phi\left(k_{a,s},k_{i,b}\right)\right|^{2} \\ \nonumber &=& \left(\frac{N\epsilon}{\sqrt{2}}\right)^2\times\left( \sqrt{\frac{\pi }{2 (A+B) \left(4 A B+\phi^{2}_{a,b}\right)}}\right)\\ \nonumber && \times \left(\frac{f}{d_{1,2}}\right) e^{-\frac{8 A B K_{\rho_{a,b}}^2 \phi_{a,b}^2}{(A+B) \left(4 A B+\phi_{a,b}^2\right)}},
\end{eqnarray}
 where $\phi_{a,b}= \frac{f^2}{2kd_{1,2}}$, $K_{\rho_{a,b}}=\frac{k\rho_{a,b}}{f}$ and k is the magnitude of wave vector for signal and idler along the propagation direction. The intensity is clearly a Gaussian function whose width is:
 \begin{equation}
  \sigma_{G}=\sqrt{\frac{(L+k_{p}w^{2}_{p})(f^{4}k_{p}+16d_{1,2}k^{2}Lw^{2}_{p})}{8f^{2}k^{2}w_{p}^{2}k_{p}L}}. 
 \end{equation}
 It can be checked that for $d_{1,2}\rightarrow 0$ and $1/\sigma_{t}>>1/\sigma_{l}$, the width simplifies to $\sigma_{G}\propto \frac{\lambda f}{2\pi w_{p}}$ meaning that $\sigma_{G}$ mainly depends on the transverse pump width. For infinite pump width under this condition, the width of Gaussian shrinks to a point. Intensity distribution is plotted in Fig. \ref{intensityA/B} for parameters of practical interest that satisfies the condition $1/\sigma_{t}>>1/\sigma_{l}$. Observed width of the intensity distribution that represents position distribution of signal or idler photon at the far field plane, i.e.,  mode size, depends on both pump width and phase matching function. For $1/\sigma_{t}<<1/\sigma_{l}$, it is only dominated by the longitudinal phase matching function as expected. Far field mode size, FWHM of intensity distribution is found to be approximately 0.012 mm, which increases with the propagation distance as evident from the Fig.\ref{intensityA/B}b. 
Another relevant parameter for finding the intensity fluctuation is the intensity square average , which can be expressed as (see Appendix \ref{DV} for details):
\begin{eqnarray}\label{IntensityS}
\langle I^{2}_{a,b}\rangle &=& \langle \hat{E}^{\dagger}\left(\rho_{a,b}\right)\hat{E}\left(\rho_{a,b}\right)\hat{E}^{\dagger}\left(\rho_{a,b}\right)\hat{E}\left(\rho_{a,b}\right)\rangle \\ \nonumber 
&=& N^{2}\epsilon^{2} \\ && \nonumber \times\int dk_{i,s}\left|\int dk_{a,b}g^{2}_{a,b}\left(\rho_{a,b},k_{a,b}\right)\Phi\left(k_{a,s},k_{i,b}\right)\right|^{2}
\end{eqnarray}
Looking at second line of both Eq.\ref{Intensity} and Eq.\ref{IntensityS}, it is clear that intensity square average for bi-photon state in Eq.\ref{SPDC1} can be obtained form the intensity average if the electric field observable is written in the following form
\begin{equation}
\hat{E}\left(\rho_{j}\right)=\int d k_{j} g^{2}\left(\rho_{j},k_{j}\right)\hat{a}_{k_{j}}.
\end{equation}
The difference in the expression of electric field with respect to Eq.\ref{EF} is square of the effective propagator. This difference will make the Intensity square average profile different with respect to intensity average at different distances away from the far field while keeping the same total average value over $\rho_{a,b}$ in both cases. Square of propagator term in electric field also needs a normalization factor which can be easily obtained following the procedure mentioned in Appendix \ref{SII}, and with this change the intensity square average for the setup, shown in Fig.\ref{scheme}, is written as
\begin{eqnarray}\label{IntensityS2}
\langle I^{2}_{a,b}\rangle &=& \left(\frac{N\epsilon}{\sqrt{2}}\right)^2\left(\sqrt{\frac{\pi }{2 (A+B) \left(4 A B+\phi_{a,b}^2\right)}}\right)\\ \nonumber && \times \left(\frac{2f}{d_{1,2}}\right) e^{-\frac{32 A B K_{\rho_{a,b}}^2 \phi_{a,b}^2}{(A+B) \left(4 A B+\phi_{a,b}^2\right)}},
\end{eqnarray}
which is plotted in Fig.\ref{intensityFig2}. Normalization of effective field propagator plays a pivotal role, without which it is not possible to get correct photon number correlation  from intensity measurements and this point will be discussed in the next sections. All previous works up to now, that deal with field propagation and intensity measurements, consider only the phase (exponential) part the propagator and often miss the importance of the normalization.
Intensity square average appears identical to the intensity average at the far-field. Nevertheless, there is a clear differences between the two at propagation distance away from the far-field plane as evident from the figure: The maximum value of intensity square average increases to double by reducing its width to half with respect to intensity average and the former is observed reaching the same maximum value of the latter after propagating double the distance. \par
\begin{figure}[htb]
	\centering
	\includegraphics[width= 8cm, height= 8cm]{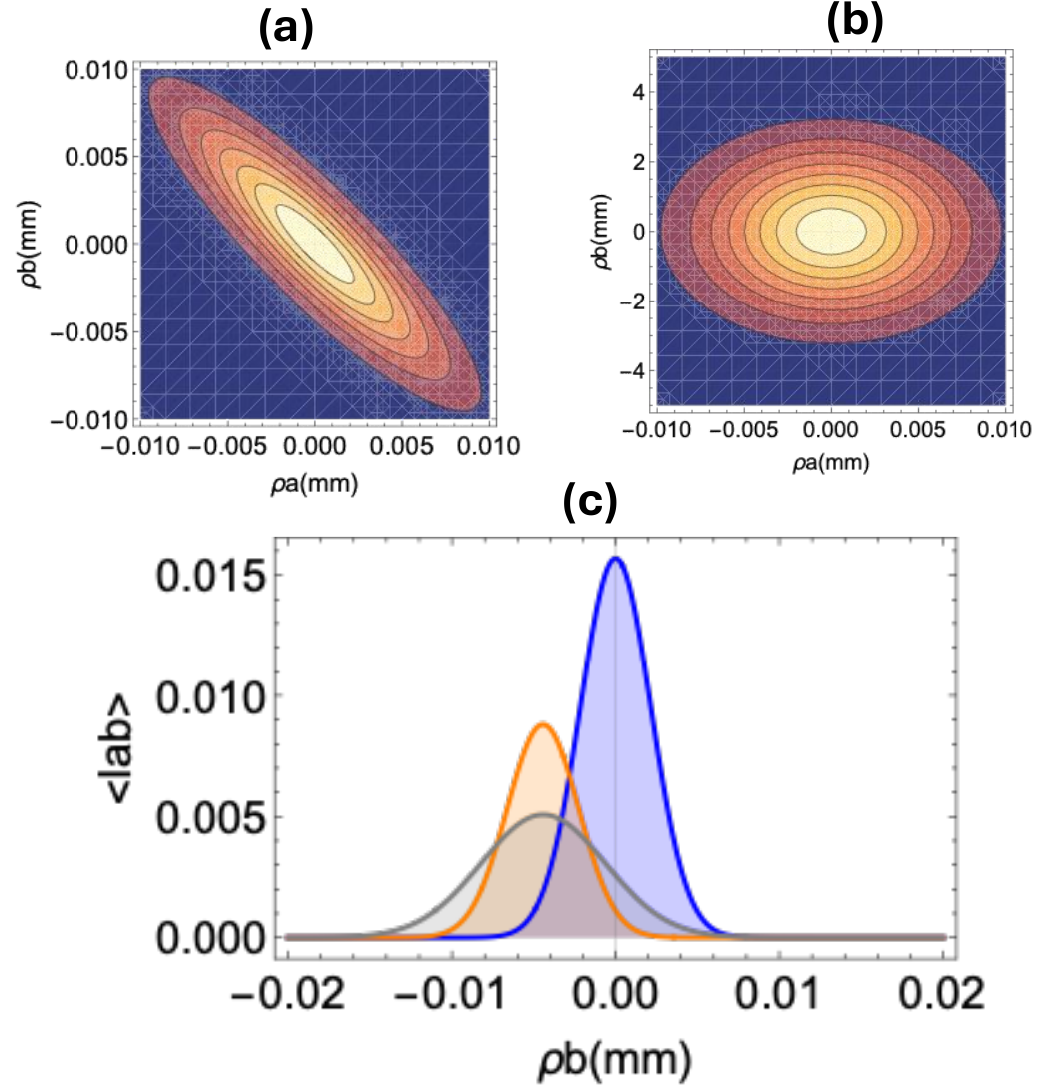}. \caption{Intensity-intensity correlation function at two detectors placed at different longitudinal distances from the far field plane for $k_{p}$ evaluated at $\lambda_{p}$=405 nm, $k$ evaluated at $\lambda$=810nm,$L=20 mm$,$w_{p}=0.15 mm$, $\epsilon=0.001$ and $f=5 mm$: a) $d_{1}\approx 0$,$d_{2}\approx 0$ b) $d_{1}\approx 0$,$d_{2}\approx 50mm$ c) Expected position uncertainty of idler when position of signal is supposed to be at: "$\rho_{a}=0$, $d1=0$" (blue curve),"$\rho_{a}=0.005$, $d1=0.01$" (orange curve) and "$\rho_{a}=0.005$, $d1=0.1$" (gray curve); area under the curve for the latter two cases remains the same.}
    \label{correlationfunction}
\end{figure}

 Intensity-intensity correlation function at the two disjoint detectors $D_{a}$ and $D_{b}$ is given by (see Appendix \ref{DV} for details)
\begin{equation}
\langle I_{a}I_{b}\rangle=N^{2}\epsilon^{2}\left|\int dk_{a}dk_{b}g_{a}\left(\rho_{a},k_{a}\right) g_{b}\left(\rho_{b},k_{b}\right)\Phi\left(k_{a},k_{b}\right)\right|^{2}
\end{equation}
Substituting the expression of respective propagators and the bi-photon amplitude and subsequently evaluating the double integral, the intensity-intensity correlation function can be written as follows and the same is plotted in Fig.\ref{correlationfunction}:

\begin{eqnarray}
\langle I_{a}I_{b}\rangle &=& N^{2}\epsilon^{2} e^{\left(\frac{2\left(X_{1}M_{1}+Y_{1}M_{2}\right)}{M_{1}^{2}+M_{2}^{2}}\right)}\times \\ \nonumber && \left(\frac{\left(\frac{\epsilon N_{\epsilon}}{2}\right)^{2}\times\left(\frac{f^{2}}{d_{1}d_{2}}\right)}{\sqrt{\left(4AB-\phi_{a}\phi_ {b}\right)^{2}+\left(A+B\right)^{2}\left(\phi_{a}+\phi_ {b}\right)^{2}}}\right),
\end{eqnarray}
where

\begin{eqnarray}\nonumber
X_{1}&=&K^{2}_{\rho_ {b}}\left((A+B)^{2}\phi_{b}^{2}-\phi_{a}\phi_{b}^{3}\right)\\ \nonumber && + K^{2}_{\rho_ {a}}\left((A+B)^{2}\phi_{a}^{2}-\phi_{a}^{2}\phi_ {b}^{2}\right)\\ \nonumber &&-2\left(A^{2}-B^{2}\right)\phi_{a}\phi_{b} K_{\rho_{a}}K_{\rho_{b}},
\end{eqnarray}

\begin{eqnarray}\nonumber
Y_{1}&=&2\left(A-B\right)\phi a\phi b^{2}K_{\rho_ {a}}K_{\rho_ {b}}\\ \nonumber &&-2\left(A+B\right)\phi a^{2}\phi b K^{2}_{\rho_ {a}}\\ \nonumber &&-\phi b^{2}\left(\phi a+\phi b\right)\left(A+B\right)K^{2}_{\rho_ {b}},
\end{eqnarray}

\begin{eqnarray}\nonumber
M_{1}=\phi_{b}^{2}\left(A+B\right)+2\left(A+B\right)\phi_ {a}\phi_{b}-4AB\left(A+B\right),
\end{eqnarray}

\begin{eqnarray}\nonumber
M_{2}=\left(A+B\right)^{2}\left(\phi_{a}+\phi_{b}\right)-\phi_{a}\phi_{b}^{2}+4AB\left(\phi_{b}\right).
\end{eqnarray}

The correlation function is clearly a Gaussian like intensity and intensity square averages and behaves similarly at distance away from the far field; the uncertainty in the relative propagation direction ( transverse wave vector) at near field or spatial position distribution at far field of bi-photon is the coherence size, $\Delta_{c}$, which is nearly the same with respect to that of individual mode size as evident from the Fig. \ref{correlationfunction} (a). Intensity-intensity correlation deteriorates away from the center. For signal photon's probable position at $\rho_{a}$, its twin is expected to be around $\rho_{b}=-\rho_{a}$, with position uncertainty given by the width (FWHM) of the Idler contained inside the correlation function, showing spatial correlation between the bi-photons; the uncertainty also increases with the propagation distance as seen in Fig.\ref{correlationfunction} (c). From these analysis, the coherence size at far-field plane is estimated to be 0.012 mm and it mainly depends on the transverse pump width by the relation $\Delta_{c}= \frac{\sqrt{2}\lambda f}{2\pi w_{p}}$ \cite{Brida:2008,Speckle:2008}. \par Intensity variance $\langle\Delta^{2}I_{a,b}\rangle = \langle I_{a,b}^{2}\rangle-\langle I_{a,b}\rangle$ and covariance $\langle\Delta I_{a}\Delta I_{b}\rangle=\langle I_{a}I_{b}\rangle-\langle I_{a}\rangle\langle I_{b}\rangle$ can also be calculated which are relevant for finding noise reduction factor (NRF) based on intensity measurement which reads as
\begin{equation}
    NRF = \frac{\langle\Delta^{2}I_{a}\rangle +\langle\Delta^{2}I_{b}\rangle-2\langle\Delta I_{a}\Delta I_{b}\rangle}{\langle I_{a}\rangle+\langle I_{b}\rangle}.    
\end{equation}
NRF is a measure of non-classical correlation that lies in the range of 0 (perfect quantum correlation) to 1 (classical like correlation). It is easy to check that two coherent beams are classical like in the NRF formalism. Several works demonstrate the photon number correlation advantage of bi-photon states in terms NRF at the far field but "does the same hold for intensity correlation?"  and "in what regime intensity correlation becomes photon number correlation?" are not clear so far. As already stated in the previous sections, this is the first work for finding correlation beyond the far field plane both in terms of intensity and photon number.
In the measurement perspective, detectors measure intensity average quantities in counts; how the detector size (pixel size of a camera) that collects these averages affects the photon statistics and correlation will be discussed in the next section.
 \section{Effect of detector size on photon statistics and non-classical correlation}\label{section3}
\begin{figure}[htb]
	\centering
	\includegraphics[width= 8cm, height= 8cm]{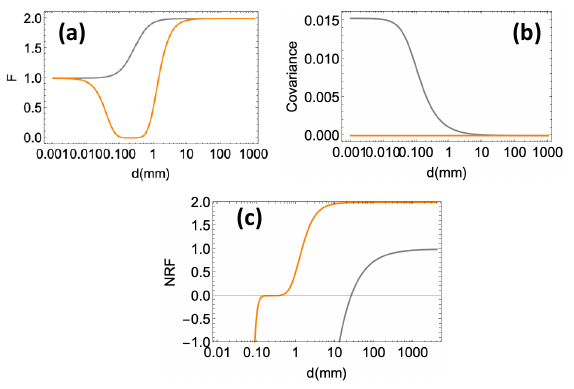} \caption{Intensity statistics versus propagation distance "$d_{2}=d$" with point like detector for $k_{p}$ evaluated at $\lambda_{p}$=405 nm, $k$ evaluated at $\lambda= 810$ nm, $L=20$ mm,$w_{p}=0.15$ mm, $\epsilon=0.001$ and $f=5$ mm; Gray curve and Orange curves are for detectors placed at spatial positions $\rho_{a,b}=0.001$ and$\rho_{a,b}=0.03$ respectively: a) Fano Factor b) Covariance c) NRF}
    \label{Statistics}
\end{figure}

 Let us consider first a situation where intensity measurements are carried with two point like detectors placed at the detection planes \cite{Strekalov:1995}. In the past decades, such detectors were used for correlated imaging applications \cite{ZHANG:2018}. Uncertainty of finding both individual and correlated photons at $\rho_{a}$ and $\rho_{b}$, that depends on the pump size and phase matching function, are discussed in the previous section. Points are considered where intensity and intensity-intensity correlation function averages are maximum/minimum. Fano Factor (defined as $F=\frac{\langle\Delta^{2}I\rangle}{\langle I\rangle}$), covariance and the NRF are calculated at those points separately; the results are plotted in Fig.\ref{Statistics}. This consideration is also a way to rule out quantum optical multi-mode definition of bi-photon state in Eq.\ref{SPDC1} provided that the statistical  quantities, defined in the previous section,  at maximum and minimum intensity points, that correspond to different transverse wave vectors, differ. 
 \par Fano factor calculated from intensity measurement  at transverse position $\rho_{b}=0.001$, around which intensity is maximum, shows Poissonian statistics for no propagation distance because of low mean number of photons, and as propagation distance "$d_{2}=d$" increases the statistics turn to thermal. On the contrary, for $\rho_{b}=0.03$ (minimum intensity point), Fano factor shows non-classical photon statistics ($F<1$) up to certain propagation distance "d" which can be explained from the fact that the emitted photon is well outside of the coherence size showing Fock state behavior in that regime. This is also clearly evident from Fig. \ref{Statistics}(b) for the same range of d; covariance is maximum as $d\rightarrow{0}$ for $\rho_{b}=0.001=-\rho_{a}$ and deteriorates as the transverse position move to $\rho_{b}=0.03=-\rho_{a}$ regardless of d. \par Unlike Fano factor and covariance, the value of NRF lies outside of its normal range for $d\rightarrow{0}$ which is an unexpected result. However, it still show classical like correlation at high d  for $\rho_{b}=0.001$ as expected; the only difference with respect to $\rho_{b}=0.03$ is that for the latter case the NRF resembles to the form of Fano factor because in this case both the intensity variance at detector "A" and covariance measured at both detectors tend to zero. A negative region in NRF appears even at small propagation distance including the far field plane ($d\rightarrow{0}$) for photons collected from the transverse positions $\rho_{b}=0.001=-\rho_{a}$ and $\rho_{b}=0.03=-\rho_{a}$. The negative region appears because variance of individual photons is found to be smaller than the bi-photon covariance. These results clearly suggest that the far field position points corresponding to transverse wave vectors in the near field on the correlation function and individual intensity profile are multi-modes relevant for intensity measurements, but the entire intensity and intensity-intensity correlation profile belongs to two modes (bi-photons) of the SPDC radiation. Although two photon formalism is explicitly carried in this work, but it can be extended to natural multi photon structure of SPDC \cite{Ivano:2009}. \par Intensity covariance provides correct result regardless of detector size, whereas the NRF is more sensitive to the measurement and provides peculiar outcome when the detection size is smaller than the coherence size $\Delta_{c}$. Therefore, it is inferred that point-like detectors may be sufficient to some extent for intensity-intensity correlation as evident from the previous works but they are not sufficient to establish non-classical photon number correlation between the bi-photons. \par Now let us consider a situation where detector of detection size, say pixel size of a CCD camera $2\Delta$, collects the intensity distribution; mathematically the mode collection process is carried by integrating the transverse intensity averages profile from $-\Delta$ to $\Delta$ so that the intensity average terms can be put in terms of photon number averages as follows: $\langle n_{a,b}\rangle =\int_{-\Delta}^{\Delta}\langle I_{a,b}\rangle d\rho_{a,b}, \langle n^{2}_{a,b}\rangle=\int_{-\Delta}^{\Delta}\langle I^{2}_{a,b}\rangle d\rho_{a,b}$ and $\langle n_{a}n_{b}\rangle=\int_{-\Delta}^{\Delta}\langle I_{a}I_{b}\rangle d\rho_{a}d\rho_{b}$. Photon number variance, $\langle\Delta^{2}n_{a,b}\rangle=\langle n^{2}_{a,b}\rangle-\langle n_{a,b}\rangle^{2}$ and covariance, $\langle\Delta(n_{a},n_{b})\rangle=\langle n_{a}n_{b}\rangle-\langle n_{a}\rangle\langle n_{b}\rangle$ are then obtained. 
A quick way to check the correctness of transforming intensity averages to photon number averages is the variance of photon number difference, i.e, $\langle\Delta^{2}\left(n_{a}-n_{b}\right)\rangle$, that should be zero for perfect photon number correlated SPDC state. Readers can check that without considering proper normalization factor for the effective propagator and its exponents (see Appendix \ref{SI} for details), this condition can not be achieved even for the mode collection carried at the far field plane by integrating from -$\Delta_{c}/2$ to $\Delta_{c}/2$. Therefore, in addition to requirement of finite detector size in the collection of bi-photons, proper normalization of field propagator and its exponents are also paramount for obtaining photon number correlation of bi-photons in the field propagation approach. \par Following assumption is made for realistic measurement scenario: Detection size remains the same at both far-field and the plane away from it.
\begin{figure}[htb]
	\centering
	\includegraphics[width= 6.5cm, height= 8.5cm]{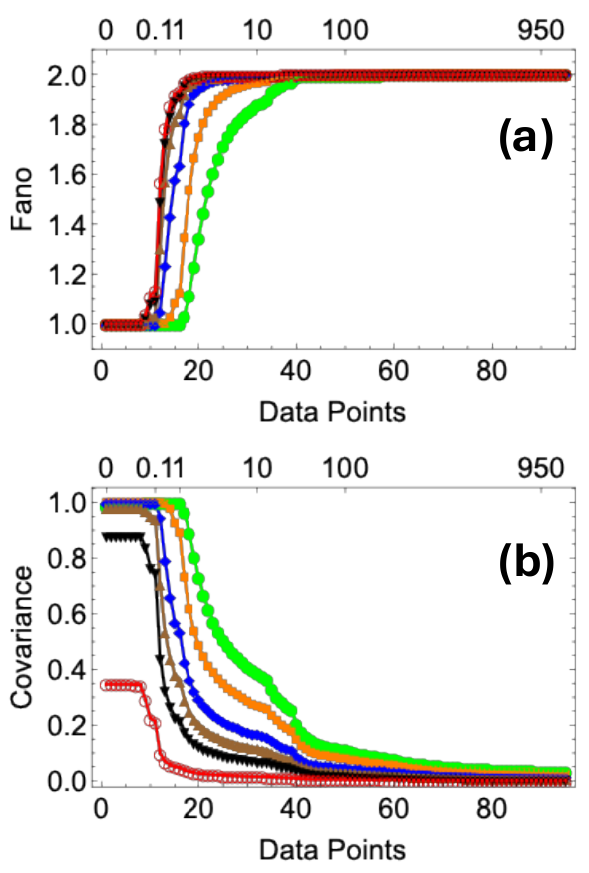} \caption{Plot of photon statistics versus propagation distance in mm (top) with arbitrary detection size for $k_{p}$ evaluated at $\lambda_{p}$=405 nm, $k$ calculated at $\lambda$=810 nm,$L=20 mm$,$w_{p}=0.15 mm$, $\epsilon=0.001$ and $f=5 mm$; different colors correspond to different detection size: Red for $\Delta=0.001$, black for $\Delta=0.005$, brown for $\Delta=0.01$, blue for $\Delta=0.02$, orange for $\Delta=0.05$ and green for $\Delta=0.1$ a) Fano Factor at detector "B" b) Photon number covariance between signal and idler normalized to their respective photon number variance (fluctuations) at both detectors}
    \label{Statistics1}
    \end{figure} 
Photon statistics is calculated numerically at different propagation distances away from the far field plane; Fano factor and covariance normalized to the photon number fluctuation of both signal and idler are plotted in Fig. \ref{Statistics1} against the propagation distance $d$ (top) and corresponding data points (bottom). \par Unlike the point like detector case, where Fano factor shows Fock state behavior at points where both intensity and covariance were minimum, for transverse mode collection case with finite detection size $2\Delta$, it shows Poissonian photon statistics around $d\approx 0 mm$ and becomes thermal as "d" increases. The individual photon statistics does not differ much when the the detection size, $2\Delta$, is smaller than the coherence size, $\Delta_{c}$; the only observed difference for the opposite case is that the thermal regime is reached relatively late as the relative size of the detection increases with respect to the coherence size $\Delta_{c}$ as evident from the Fig.\ref{Statistics1} (a).In the photon number basis, the two mode bi-photon state in Eq.\ref{SPDC1} has no definite number of photons, its individual mode photon number fluctuation and covariance for this propagation scheme is depicted in Fig.\ref{Statistics1} (b); covariance increases with relative increase in the detection size $2\Delta$ with respect to coherence size $\Delta_{c}$ around the far field plane and it's magnitude for different $\Delta$ deteriorate as the propagation distance increases and converges to a very low value without reaching zero even at long propagation distances. \par Covariance reaches maximum for $\Delta=0.1$ mm and any further increase in the detection size does not provide any correlation advantage. It is estimated that 50$\%$ of the bi-photon correlation loss takes place quickly at a propagation distance of approximately 5 mm from the far field plane, and at further propagation of nearly 50 mm and 1000 mm, it increases further up to 90$\%$ and $\approx 99\%$ respectively. Like the Fano factor case, the threshold distance point, at which covariance deteriorates, is relatively high as $\Delta$ increases and the propagation distance points at which the transition takes place is nearly the same for both the Fano factor and the covariance. It is intriguing to check the NRF for the case of finite detection size because the results had mislead for point like detectors.
\begin{figure}[htb]
	\centering
	\includegraphics[width= 7.5cm, height= 5.5cm]{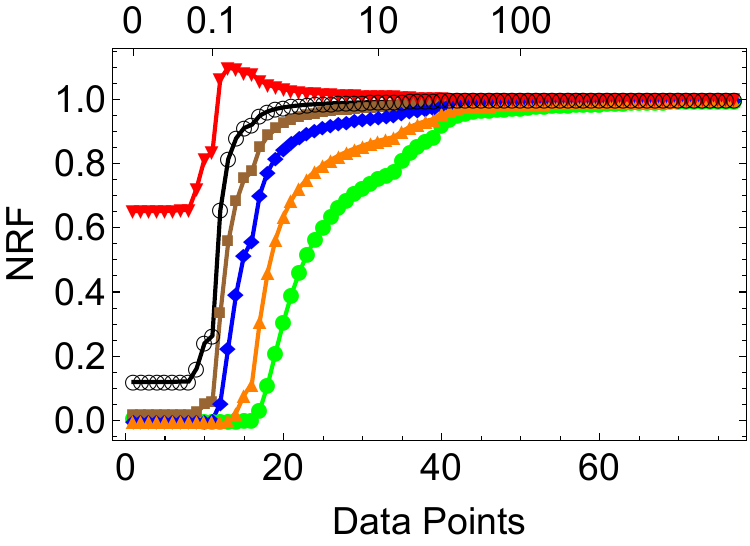} \caption{Plot of noise reduction factor versus propagation distance in mm (top) with arbitrary detection size for $k_{p}$ evaluated $\lambda_{p}$=405 nm, $k$ evaluated at $\lambda$=810nm,$L=20 mm$,$w_{p}=0.15 mm$, $\epsilon=0.001$ and $f=5 mm$; different colors correspond to different detection size: Red for $\Delta=0.001$, black for $\Delta=0.005$, brown for $\Delta=0.01$, blue for $\Delta=0.02$, orange for $\Delta=0.05$ and green for $\Delta=0.1$ }
    \label{Statistics2}
\end{figure} 
\par NRF shows non-classical photon number correlation for detection size larger than the coherence size which is clear from the Fig.\ref{Statistics2}; it does not give the correct result for the opposite case, for instance, see the red curve that corresponds to $\Delta=0.001$ ($2\Delta < \Delta_{c}$) where its value goes above the range. It is imperative to mention that both Fano and covariance are not so sensitive to the detection size as both stay  within the correct range, whereas NRF only gives correct photon number correlation when the detection size is larger than the bi-photon coherence size. NRF decreases around the far field plane in the opposite case, for instance, for $\Delta=0.005$ mm (black curve) and $\Delta=0.001$ mm (red curve), it show nearly about 10$\%$ and 70$\%$ correlation loss respectively with respect to the case of perfect photon number correlation, i.e, $NRF=0$. Propagation away from the far field plane also deteriorates the non-classical correlation and it reaches classical regime progressively showing $1-\eta_{eff}$ scaling similar to one shown in \cite{Nigam:2017}, where $\eta_{eff}$ is the overall system loss due to detection and propagation. This type of scaling with propagation distance can be explained from the fact that at far field bi-photons are perfectly collected (no loss $\eta_{eff}=1$), but as the propagation increases their size also increases and collection loss also increases ($\eta_{eff}\rightarrow{0}$) proportionately due to fixed detection size.\par The transition of NRF from quantum  to classical is observed at the same propagation distance points where Fano factor and covariance transition took place from Poissonian to thermal and maximum to minimum respectively. Furthermore, it is observed that higher is the detection size with respect to coherence size, the later the correlation deteriorates and the later the correlation enters the classical regime similar to the case of both Fano factor and covariance. For instance, for $\Delta=0.1$ mm (green curve) the deterioration takes place nearly at propagation distance of 1 mm, and for $\Delta=0.01$ mm (brown curve) it occurs at a propagation distance of 0.001 mm. NRF follows the same trend like covariance which is evident from the following: for $\Delta=0.1$ mm, 50$\%$ (NRF=0.5), 90$\%$ (NRF=0.9) and 99$\%$ (NRF=0.99) of non-classical correlation loss takes place at a propagation distance of approximately 5 mm, 50 mm and 1000 mm from the far field plane respectively.\par In 2D imaging works, NRF $\leq$ 0.5 is known to beat the classical direct one path imaging whereas NRF $<$ 1 beats the differential classical scheme \cite{Nigam:2017} and provides enhanced signal to noise ratio with respect to coherent and split thermal state. Achieving the former condition is practically challenging, whereas the latter condition is achievable which may be useful for enhancing the signal to noise ratio for 3D quantum imaging applications.
\section{Conclusions}
I have developed a scheme that correctly estimates statistical quantities including photon number correlation of SPDC bi-photon states with relative propagation difference from the far field plane using field propagation approach. The importance of considering proper normalization factor for the field propagator has also been discussed. Without this normalization, photon number correlation between bi-photons is not correctly obtained. Furthermore, normalized bi-photon state with the correct superposition and mathematical structure is considered that provides both intensity-intensity correlation and photon number non-classical correlation depending on the measurement scenarios. \par It is shown that individual intensity and intensity-intensity correlation function are maximum and minimum respectively at two spatially separated points are very different. This suggests that these spatial points corresponding to wave vectors in the near field do  not correspond to two different individual modes/correlated modes as per quantum optics, rather the entire intensity/intensity-intensity correlation profile containing such points belongs to individual signal-idler photon size/ coherence size of bi-photons itself. In other words, bi-photon can span multiple transverse wave vector modes, but quantum optically the state is a two mode state in the photon number basis. Both individual and correlated mode sizes are found to depend on transverse width of pump and phase matching function, but when the width of Gaussian corresponding to transverse phase matching function in the bi-photon amplitude dominates then both of the mode sizes are only controlled by the transverse width of the pump. \par I have also demonstrated the importance of detection size for transverse mode collection. If detection size is smaller than transverse coherence size, then only intensity-intensity correlation is valid and in this case the mode collection does not correctly provide photon number correlation. Fano factor and covariance are less sensitive to this condition than the noise reduction factor. Both individual and correlated modes spread when they propagate beyond far field and collection loss is inevitable due to fixed detection size. I confirmed that measured non-classical photon number correlation of bi-photons with two detectors is maximum at the far-field plane but it deteriorates as one detector moves away from it due to propagation dependent loss factor. Intensity-intensity correlation also follows this trend. \par Results show that 50$\%$ of non-classical correlation is lost at a propagation distance of about 5 mm, but for the remaining photon number correlation to disappear it takes nearly two hundred times the propagation distance with respect to the former. Longitudinal coherence effectively exists nearly up to the same propagation distance, where the non-classical photon number correlation starts to turn classical, and vanishes asymptotically at very long propagation distance. An extension of the two photon scheme to natural multi-photon (-usually referred as multi modes in the photon number measurements) regime of SPDC state is possible, as photons are independent of each other which will be presented in future works.  Therefore, this is a very fundamental piece of work, involving field propagation, that establish a clear connection between intensity and photon number measurements beyond the far field plane and it may be relevant  for 3D quantum imaging applications and fundamental photon propagation paradox problems \cite{Hoffman:2017,Onno:2003}.
\acknowledgements
The author would like to thank the National Quantum Science and Technology Institute (NQSTI) for supports.The author would also like to thank Francesco Pepe for fruitful discussions.
\appendix
\section{Derivation of normalization constants, intensity statistics and correlation at near field}\label{SI}
Let us consider a situation where a single photon is de-localized in its continuously varying transverse wave vector mode "$k_{s}$", given by the expression $\vert\Psi\rangle_{s}=\int dk_{s}\Phi(k_{s})\vert 1_{k_{s}}\rangle$; all the possible wave vector modes with different subscript belong to the same Hilbert space.
For state $\vert\Psi\rangle_{s}$, where the single photon is de-localized, the inner product with itself follows as
\begin{equation}
 \langle\Psi\vert\Psi\rangle_{s} =\int dk_{s}|\Phi(k_{s})|^{2},
\end{equation}
where $\langle 1_{k'_{s}}\vert 1_{k_{s}}\rangle=\delta(k_{s}-k'_{s})$ holds as long as $k_{s}$ and $k'_{s}$ are continuous; for discrete case the Dirac Delta can be replaced with Kronecker Delta. In the measurement point of view, since creation and annihilation operators act on photon number state, the action of photon annihilation observable associated with mode point $k_{m}$ on the de-localized state $\vert\Psi\rangle_{s}$ is
\begin{eqnarray}\label{Annihilationid}
    \hat{a}_{k_{m}}\vert\Psi\rangle_{s}=&\int dk_{s}\Phi(k_{s})\delta(k_{s}-k_{m})\vert 0_{k_{s}}\rangle\\  & \nonumber = \Phi (k_{m})\vert 0_{k_{m}}\rangle
\end{eqnarray}
Since, the vacuum state $\vert 0_{k_{m}}\rangle$ has no de-localization effect, the subscript $k_{m}$ can be omitted, for simplicity.
\subsection{Normalization constants}
Normalization condition for standard the bi-photon state $\vert\Phi\rangle_{1,2}$, $\langle\Phi\vert\Phi\rangle_{1,2}=1$, can be written as
\begin{equation}
|N'|^{2}\int\int dk_{s} dk_{i} |\Phi(k_{s},k_{i})|^{2}=1
\end{equation}
Substituting the bi-photon amplitude, which is a Gaussian function and using the Integral identity $\int dx e^{-ax^{2}} e^{bx}  =\sqrt{\frac{\pi}{a}}e^{\frac{ b^{2}}{4a}}$, the normalization constant is $N'=2\sqrt{\frac{\sqrt{AB}}{\pi}}$. Since $\langle 0,0\vert\Phi\rangle_{1,2}=0$, $N_{\epsilon}=\frac{1}{\sqrt{1+\epsilon^{2}}}$ is obtained from the normalization condition of the total state $\vert\Psi\rangle_{1,2}$.
\subsection{Intensity average at near field at the exit plane of the crystal}
At the exit face, there is no field propagation. As per Eq. \ref{EF}, the electric field observable measuring an wave vector mode, say $"k_{a}"$, of signal present in the upper arm of the set up is just the photon annihilation operator associated with that wave vector. Therefore, the intensity average at point $k_{a}$ for the standard bi-photon state is
\begin{eqnarray}\label{NF1}
 \langle \hat{a}^{\dagger}_{k_{a}}\hat{a}_{k_{a}}\rangle &=& \langle\Phi\vert \hat{a}^{\dagger}_{k_{a}}\hat{a}_{k_{a}}\vert\Phi\rangle_{1,2} \\ && \nonumber = |N'|^{2}\int\int dk_{i}dk'_{i}\langle 1_{k'_{i}}\vert1_{k_{i}}\rangle \\ && \nonumber \times \langle\Phi_{s}(k'_{i})\vert \hat{a}^{\dagger}_{k_{a}}\hat{a}_{k_{a}}\vert\Phi_{s}(k_{i})\rangle,
\end{eqnarray}
where $\vert\Phi_{s}(k_{i})\rangle=\int dk_{s}\Phi(k_{s},k_{i})\vert 1_{k_{s}}\rangle$. Substituting $\langle 1_{k'_{i}}\vert 1_{k_{i}}\rangle=\delta(k_{i}-k'_{i})$ in Eq.\ref{NF1}, the intensity average at point $k_{a}$ is rewritten as
\begin{eqnarray}   
\langle \hat{a}^{\dagger}_{k_{a}}\hat{a}_{k_{a}}\rangle &=&   |N'|^{2}\int dk_{i}\langle\Phi_{s}(k_{i})\vert \hat{a}^{\dagger}_{k_{a}}\hat{a}_{k_{a}}\vert\Phi_{s}(k_{i})\rangle \\ && \nonumber = |N'|^{2} \int dk_{i} |\Phi(k_{a},k_{i})|^{2},
\end{eqnarray}
where second line is obtained using Eq.\ref{Annihilationid}. Following similar procedure, idler intensity average at near field can also be obtained. Therefore, the intensity profile of the signal or idler in the near field is a Gaussian whose width depends on the bi-photon amplitude.
\subsection{Intensity square average at near field at the exit plane of the crystal}
Intensity square average of signal at point $k_{a}$ of the near field plane for state $\vert\Phi\rangle_{1,2}$ can be written in the normal order form as
\begin{equation}\label{ISNF1}
 \langle  \hat{a}^{\dagger}_{k_{a}}\hat{a}_{k_{a}}\hat{a}^{\dagger}_{k_{a}}\hat{a}_{k_{a}}\rangle = \langle\hat{a}^{\dagger}_{k_{a}}\hat{a}_{k_{a}}\rangle +  \langle\hat{a}^{\dagger 2}_{k_{a}}\hat{a}_{k_{a}}^{2}\rangle
\end{equation}
Since the de-localized state has only one photon in the signal, the second term of Eq. \ref{ISNF1} vanishes. Therefore, the intensity square average of signal or idler is same as its intensity average.
\subsection{Intensity-intensity signal idler correlation  average at near field plane}
Since commutator, i.e, $[\hat{a}_{k_{a}},\hat{b}^{\dagger}_{k_{b}}]=0$, Intensity-intensity signal idler correlation at near field plane can be written as
\begin{eqnarray}
\langle I_{a}I_{b}\rangle= \langle\hat{a}^{\dagger}_{k_{a}}\hat{a}_{k_{a}}\hat{b}^{\dagger}_{k_{b}}\hat{b}_{k_{b}} \rangle=\langle  \hat{a}^{\dagger}_{k_{a}}\hat{b}^{\dagger}_{k_{b}} \hat{a}_{k_{a}}\hat{b}_{k_{b}}\rangle.
\end{eqnarray}
Action of annihilation operators on both signal and idler of the bi-photon state $\vert\Phi\rangle_{1,2}$ can easily follow from Eq.\ref{Annihilationid} as
\begin{equation}
\hat{a}_{k_{a}}\hat{b}_{k_{b}}\vert\Phi \rangle_{1,2}=\Phi(k_{a},k_{b})\vert 0_{k_{a}},0_{k_{b}}\rangle   
\end{equation}
Now the intensity-intensity correlation average easily follows as
\begin{equation}
 \langle I_{a}I_{b}\rangle =|\Phi(k_{a},k_{b}) |^{2}.  
\end{equation}
\section{Derivation of effective propagator}\label{SII}
Here I will derive effective propagator for the field propagation for both arms of the setup shown in Fig.\ref{scheme}. Assuming field propagation along z direction, free space propagator of the upper arm for source field propagating from crystal plane with known position $\vec{r_{0}}(\rho_{0}, z_{0}=0$) to back focal plane of the lens with position $\vec{r_{l}}(\rho_{l}, z_{l}=f)$ is 
\begin{equation}
 g_{FS1}(r_{l},\kappa)=\frac{e^{i\vec{\kappa}.(\vec{r_{l}}-\vec{r_{0}})}}{\vert\vec{r_{l}}-\vec{r_{0}}\vert},   
\end{equation}
where $\vec{\kappa}$ is the wave vector; $\rho_{0}$ and $\rho_{l}$ are the transverse positions. Decomposing $\vec{\kappa}$ into its transverse component $k_{a}$ and longitudinal component $k$, so that $\kappa^{2}=k^{2}+k^{2}_{a}$, the propagator can be written in scalar form as follows
\begin{equation}
 g_{FS1}(r_{l},k_{a})=e^{-ik_{a}\rho_{0}}\frac{e^{ikr_{l}}}{r_{l}},
\end{equation}
where $r_{l}$=$\sqrt{z^{2}_{l}+\vert\rho_{l}-\rho_{o}\vert^{2}}$. For para-axial approximation, $|\rho_{l}-\rho_{o}|^{2} << z^{2}_{l}$, one can Taylor expand to get $r_{l}$ = $z_{l}\left(1+\frac{\vert\rho_{l}-\rho_{o}\vert^{2}}{2 z^{2}_{l}}\right)$. Substituting $r_{l}$ in above equation, the one dimensional free space propagator for a source of certain transverse profile under para-axial approximation follows as
\begin{equation}
g_{FS1}(\rho_{l}-\rho_{0},k_{a})=e^{ikz_{l}}\int d\rho_{0} e^{-ik_{a}\rho_{0}} \left(\frac{e^{ik\frac{\vert\rho_{l}-\rho_{o}\vert^{2}}{2z_{l}}}}{z_{l}}\right)
\end{equation}
Integration is understood as the collection of all sub-points of the source at $\rho_{l}$. It is known that lens of focal length "f" only introduces a phase factor. Following similar approach of free space propagation along z direction, lens propagator from the back focal plane to the front focal plane under thin lens approximation is
\begin{equation}
g_{Lens}(\rho_{l})=e^{\frac{-ik\rho^{2}_{l}}{2f}}.  
\end{equation}
Finally, the free space propagator from front focal plane of the lens to the detection plane with position $(\rho_{a},z_{d}=f+d)$ easily follows from the first case as
\begin{equation}
g_{FS2}(\rho_{a}-\rho_{l})=e^{ikz_{d}}\int d\rho_{l} P(\rho_{l})\left(\frac{e^{ik\frac{\vert\rho_{a}-\rho_{l}\vert^{2}}{2z_{d}}}}{z_{d}}\right),
\end{equation}
where $P(\rho_{l})$ is the transverse profile also known as lens pupil function, which is set to one for diffraction limited thin lens. Therefore, the effective propagator for the upper arm of the set up can be written as $ g(\rho_{a},k_{a})=g_{FS1}(\rho_{l}-\rho_{0},k_{a})\times g_{Lens}(\rho_{l})\times g_{FS2}(\rho_{a}-\rho_{l})$ \cite{Shih:2018}. Substituting expression of individual propagators, the effective propagator on arm "a" can now be written in the following integral form
\begin{eqnarray}
g(\rho_{a},k_{a}) &=& \frac{e^{ik(z_{l}+z_{d})}}{z_{l}z_{d}}\int d\rho_{0} e^{-ik_{a}\rho_{0}}\nonumber\\ && \times\int d\rho_{l}e^{ik 
\left(\frac{\vert\rho_{l}-\rho_{o}\vert^{2}}{2z_{l}}-\frac{\rho^{2}_{l}}{2f}+\frac{\vert\rho_{a}-\rho_{l}\vert^{2}}{2z_{d}}\right)},
\end{eqnarray}
which can be evaluated using standard Gaussian integrals including following identity:
\begin{equation}
\int dx e^{iax^{2}} e^{-ibx}  =\sqrt{\frac{i\pi}{a}}e^{\frac{-i b^{2}}{4a}}.
\end{equation}
Collecting all the exponential terms and setting $z_{d}=f+d1$ and $z_{l}=f$, the effective propagator takes following form
\begin{equation}
g(\rho_{a},k_{a})=Ce^{ik(2f+d_{1})}e^{i\frac{f^{2}}{2kd}\left(ka-\frac{k\rho_{a}}{f}\right)^{2}}
\end{equation}
where $C=\sqrt{\frac{f}{2kd}}$ is the constant of normalization which can be obtained from the following normalization condition
\begin{equation}
\int d\rho_{a}g(\rho_{a},k_{a})g^{*}(\rho_{a},k'_{a})\approx\delta\left(k_{a}-k'_{a}\right)\nonumber
\end{equation}
\begin{equation}
\int \int dk_{a}d\rho_{a}g(\rho_{a},k_{a})g^{*}(\rho_{a},k'_{a})=1
\end{equation}
The normalization condition for effective propagator ensures that the average number of photons of the state is conserved during field propagation. Following similar approach, propagator for arm "b" can also be obtained.

\section{Derivation of intensity average quantities and correlation function at detection plane}\label{DV}
Complete quantum picture passing from near field to far field plane of the lens and beyond will be discussed. In Appendix \ref{SI}, near field intensity and correlation profiles of SPDC bi-photon is obtained. Each transverse point (wave vector mode) on the profile expands in forward directions as the field propagates producing secondary mode points. These secondary mode points are not actually modes rather they belong to one wave vector mode only. Lens, shown in the Fig.\ref{scheme}, collects all such secondary points to reconstruct the same wave vector mode at the far field plane so that ideally a one to one mapping is established. Unlike the near field case, the electric field observable, obviously, is a continuous sum of annihilation operator associated with secondary points as seen in Eq. \ref{EF}. Mathematically, operator averages at two different secondary points is relevant and summing the average over all such points gives the Intensity average quantities at the far field plane. Since a particular mode containing single photon is observed at two different secondary points, say $k_{a}$ and $k'_{a}$, $\langle 1_{k'_{a}}\vert1_{k_{a}}\rangle=1$ holds for the secondary points only whilst the action of annihilation operator associated to a secondary point will still follow Eq.\ref{Annihilationid} for obvious reasons.

\subsection{Intensity averages}
\label{SIII}
Intensity average at detector $D_{a}$ can be written as
\begin{equation}
\langle I_{a}\rangle = \langle\psi\vert \hat{E}^{\dagger}\left(\rho_{a}\right)\hat{E}\left(\rho_{a}\right)\vert\psi\rangle_{1,2}     
\end{equation}
Using Eq.\ref{EF}, $\hat{E}^{\dagger}\left(\rho_{a}\right)\hat{E}\left(\rho_{a}\right)$ can be re-written as follows
\begin{equation}
\hat{E}^{\dagger}\left(\rho_{a}\right)\hat{E}\left(\rho_{a}\right)=\iint d k_{a}d k'_{a}g(\rho_{a},k_{a})g^{*}(\rho_{a},k'_{a})\hat{a}^{\dagger}_{k'_{a}}\hat{a}_{k_{a}}
\end{equation}
Expectation value of $\hat{E}^{\dagger}\left(\rho_{a}\right)\hat{E}\left(\rho_{a}\right)$ for SPDC state given in Eq.\ref{SPDC1} becomes
\begin{equation}\label{EAV}
\langle\hat{E}^{\dagger}\left(\rho_{a}\right)\hat{E}\left(\rho_{a}\right)\rangle = \iint d k_{a}d k'_{a}g(\rho_{a},k_{a})g^{*}(\rho_{a},k'_{a})\langle \hat{a}^{\dagger}_{k'_{a}}\hat{a}_{k_{a}}\rangle,
\end{equation}
where $\langle\hat{a}^{\dagger}_{k'_{a}}\hat{a}_{k_{a}}\rangle=\langle \Psi \vert \hat{a}^{\dagger}_{k'_{a}}\hat{a}_{k_{a}}\vert\Psi\rangle_{1,2}$. Clearly the first part of Eq.\ref{SPDC1} containing vacuum does not contribute, therefore expectation value of creation and annihilation operators associated to two different secondary points can be put in the following form
\begin{eqnarray}\label{fav}
 \langle \hat{a}^{\dagger}_{k'_{a}}\hat{a}_{k_{a}}\rangle &=& \langle\Psi\vert \hat{a}^{\dagger}_{k'_{a}}\hat{a}_{k_{a}}\vert\Psi\rangle_{1,2} \\ && \nonumber = |N|^{2}\epsilon^{2}\int\int dk_{i}dk'_{i}\langle 1_{k'_{i}}\vert1_{k_{i}}\rangle \\ && \nonumber \times \langle\Phi_{s}(k'_{i})\vert \hat{a}^{\dagger}_{k'_{a}}\hat{a}_{k_{a}}\vert\Phi_{s}(k_{i})\rangle,
\end{eqnarray}
where $\vert\Phi_{s}(k_{i})\rangle=\int dk_{s}\Phi(k_{s},k_{i})\vert 1_{k_{s}}\rangle$. Signal is measured at far field only and in this case the wave vectors, associated with idler, are not secondary modes. Substituting $\langle 1_{k'_{i}}\vert 1_{k_{i}}\rangle=\delta(k_{i}-k'_{i})$ in Eq.\ref{fav}, the operator average is rewritten as
\begin{equation}   
\langle \hat{a}^{\dagger}_{k'_{a}}\hat{a}_{k_{a}}\rangle =   |N|^{2}\epsilon^{2}\int dk_{i}\langle\Phi_{s}(k_{i})\vert \hat{a}^{\dagger}_{k'_{a}}\hat{a}_{k_{a}}\vert\Phi_{s}(k_{i})\rangle 
\end{equation}
Using Eq.\ref{Annihilationid} and  $\langle 0_{k'_{a}}\vert 0_{k_{a}}\rangle=1$, the operator average is simplified as 
\begin{equation}\label{OAF}
 \langle \hat{a}^{\dagger}_{k'_{a}}\hat{a}_{k_{a}}\rangle =   |N|^{2}\epsilon^{2}\int dk_{i}\Phi(k_{a},k_{i})\Phi^{*}(k'_{a},k_{i})     
\end{equation}
Substituting operator average in Eq.\ref{EAV}, intensity at detector $D_{a}$ is obtained whose expression is
\begin{eqnarray}
\langle I_{a}\rangle &=& |N|^{2}\epsilon^{2}\int d k_{i}\int d k_{a} g(\rho_{a},k_{a}) \Phi(k_{a},k_{i}) \\ && \nonumber \times\int d k'_{a} g^{*}(\rho_{a},k'_{a}) \Phi^{*}(k'_{a},k_{i})
\end{eqnarray}
It can be easily checked that the second and third integrals are complex conjugate to each other. Therefore, the intensity at $D_{a}$ can be written in the following compact form
\begin{equation}\label{CFIa}
\langle I_{a}\rangle= |N|^{2}\epsilon^{2}\int d k_{i}\abs{\int d k_{a} g(\rho_{a},k_{a}) \Phi(k_{a},k_{i})}^{2}
\end{equation}
Following similar steps average intensity at $D_{b}$ easily follows as
\begin{equation}\label{CFIb}
\langle I_{b}\rangle= |N|^{2}\epsilon^{2}\int d k_{s}\abs{\int d k_{b} g(\rho_{b},k_{b}) \Phi(k_{s},k_{b})}^{2}
\end{equation}

\subsection{Intensity square averages}
\label{SI2}
Intensity square average at detector $D_{a}$ can be written as
\begin{equation}
\langle I^{2}_{a}\rangle = \langle\Psi\vert \hat{E}^{\dagger}\left(\rho_{a}\right)\hat{E}\left(\rho_{a}\right)\hat{E}^{\dagger}\left(\rho_{a}\right)\hat{E}\left(\rho_{a}\right)\vert\Psi\rangle_{1,2}
\end{equation}
Using Eq.\ref{EF}, the intensity square average can be written in terms of product of creation and annihilation operator average at four secondary points as follows:
\begin{eqnarray}\label{ISAF}
 \langle I^{2}_{a}\rangle &=\int dk_{i}\iint d k_{a}d k'_{a} g(\rho_{a},k_{a})g^{*}(\rho_{a},k'_{a}) \\ & \nonumber \times \iint d k''_{a}d k'''_{a} g(\rho_{a},k''_{a})g^{*}(\rho_{a},k'''_{a}) \\ & \nonumber \times |N|^{2}\epsilon^{2}\langle\Phi_{s}(k_{i})\vert\hat{a}^{\dagger}_{k'_{a}}\hat{a}_{k_{a}}\hat{a}^{\dagger}_{k'''_{a}}\hat{a}_{k''_{a}}\vert\Phi_{s}(k_{i})\rangle,
\end{eqnarray}
Since a single photon is de-localized in the state $\vert\Phi_{s}(k_{i})\rangle$, the creation and annihilation operators average at four different secondary points can be reduced to two for the following combinations:
\begin{eqnarray}
\langle\hat{a}^{\dagger}_{k'_{a}}\hat{a}_{k_{a}}\hat{a}^{\dagger}_{k'''_{a}}\hat{a}_{k''_{a}}\rangle &=&\delta(k_{a}-k''_{a})\delta(k'_{a}-k'''_{a})\\ && \nonumber \langle\Phi_{s}(k_{i})\vert\hat{a}^{\dagger}_{k'_{a}}\hat{a}_{k_{a}}\hat{a}^{\dagger}_{k'''_{a}}\hat{a}_{k''_{a}}\vert\Phi_{s}(k_{i})\rangle  
\end{eqnarray}
and 
\begin{eqnarray}
\langle\hat{a}^{\dagger}_{k'_{a}}\hat{a}_{k_{a}}\hat{a}^{\dagger}_{k'''_{a}}\hat{a}_{k''_{a}}\rangle &=&\delta(k_{a}-k'_{a})\delta(k''_{a}-k'''_{a})\\ && \nonumber \langle\Phi_{s}(k_{i})\vert\hat{a}^{\dagger}_{k'_{a}}\hat{a}_{k_{a}}\hat{a}^{\dagger}_{k'''_{a}}\hat{a}_{k''_{a}}\vert\Phi_{s}(k_{i})\rangle  
\end{eqnarray}.
It can be easily checked that the operator average for the second combination gives more than one photon presenting multi-photon measurement scenario and secondly, position of a wave vector mode never forms on the far field plane.
Therefore, choosing the first combination, and using the integral identity $\int dk f(k)\delta(k-k')=f(k')$ repeatedly, Eq.\ref{ISAF} can be simplified reducing the number of integrals as follows
\begin{eqnarray}
\label{ISS}
 \langle I^{2}_{a}\rangle &=\int dk_{i}\int d k_{a} g^{2}(\rho_{a},k_{a})\int d k'_{a}g^{*2}(\rho_{a},k'_{a})\\ & \nonumber \times |N|^{2}\epsilon^{2}\langle\hat{a}^{\dagger}_{k'_{a}}\hat{a}_{k_{a}}\hat{a}^{\dagger}_{k'_{a}}\hat{a}_{k_{a}}\rangle
\end{eqnarray}
Action of $\hat{a}^{\dagger}_{k'_{a}}\hat{a}_{k_{a}}$ on state $\vert\Phi_{s}(k_{i})\rangle$ is
\begin{eqnarray}
\hat{a}^{\dagger}_{k'_{a}}\hat{a}_{k_{a}} \vert\Phi_{s}(k_{i})\rangle &=&\Phi(k_{a},k_{i})\hat{a}^{\dagger}_{k'_{a}}\vert 0_{k_{a}}\rangle \\ && \nonumber = \Phi(k_{a},k_{i})\vert 1_{k'_{a}}\rangle,
\end{eqnarray}
which implies that 
\begin{equation}
\langle \Phi_{s}(k_{i})\vert \hat{a}^{\dagger}_{k'_{a}}\hat{a}_{k_{a}} =\Phi^{*}(k'_{a},k_{i})\langle 1_{k_{a}}\vert 
\end{equation}
The operator average at two secondary points becomes
\begin{equation}
\langle\hat{a}^{\dagger}_{k'_{a}}\hat{a}_{k'_{a}}\hat{a}^{\dagger}_{k_{a}}\hat{a}_{k_{a}}\rangle = 
\Phi(k_{a},k_{i})\Phi^{*}(k'_{a},k_{i})
\end{equation}
Substituting above in Eq.\ref{ISAF}, Intensity square average becomes
\begin{eqnarray}\label{ISSimplified}
 \langle I^{2}_{a}\rangle =& |N|^{2}\epsilon^{2}\int d k_{i} \\ & \nonumber \times \int d k_{a} g^{2}(\rho_{a},k_{a})\Phi(k_{a},k_{i})\\ & \nonumber \times \int d k'_{a}g^{*2}(\rho_{a},k'_{a})\Phi^{*}(k'_{a},k_{i})
\end{eqnarray}
The second and third integrals in Eq.\ref{ISSimplified} are complex conjugate to each other. Therefore, intensity square average at $D_{a}$ can be put in the compact form as
\begin{eqnarray}\label{CFISa}
 \langle I^{2}_{a}\rangle =& |N|^{2}\epsilon^{2}\int d k_{i} \\ & \nonumber \times \abs{\int d k_{a} g^{2}(\rho_{a},k_{a})\Phi(k_{a},k_{i})}^{2},
\end{eqnarray} 
Similarly, intensity square average at $D_{b}$ can be written as 
\begin{eqnarray}\label{CFISb}
 \langle I^{2}_{b}\rangle =& |N|^{2}\epsilon^{2}\int d k_{s} \\ & \nonumber \times \abs{\int d k_{b} g^{2}(\rho_{b},k_{b})\Phi(k_{b},k_{s})}^{2},
\end{eqnarray}

\subsection{Intensity Intensity correlation function}
Intensity Intensity correlation function at two disjoint detectors, namely $D_{a}$ and $D_{b}$, placed at transverse position $\rho_{a}$ and $\rho_{b}$ respectively can be written as
\begin{equation}
\langle I_{a}I_{b}\rangle = \langle\Psi\vert \hat{E}^{\dagger}\left(\rho_{a}\right)\hat{E}\left(\rho_{a}\right)\hat{E}^{\dagger}\left(\rho_{b}\right)\hat{E}\left(\rho_{b}\right)\vert\Psi\rangle_{1,2}  
\end{equation}
Since $\hat{E}(\rho_{a})$ and $\hat{E}(\rho_{b})$ as well as their Hermitian adjoint commute with each other, the intensity intensity correlation function can be re-written as
\begin{equation}
 \langle I_{a}I_{b}\rangle = \langle\chi\vert\chi\rangle ,  
\end{equation}
where $\vert\chi\rangle=\hat{E}\left(\rho_{a}\right)\hat{E}\left(\rho_{b}\right)\vert\psi\rangle_{1,2}$. Substituting expression of electric field given in Eq.\ref{EF}, $\langle\chi\vert\chi\rangle$ becomes
\begin{eqnarray}\label{Nor}
\langle\chi\vert\chi\rangle &=  \iint d k_{a}d k_{b}g(\rho_{a},k_{a})g(\rho_{b},k_{b})\\ & \nonumber \times \iint d k'_{a}d k'_{b}g^{*}(\rho_{a},k'_{a})g^{*}(\rho_{b},k'_{b}) \\ & \nonumber \times \langle\psi\vert\hat{b}^{\dagger}_{k'_{b}}\hat{a}^{\dagger}_{k'_{a}}\hat{a}_{k_{a}}\hat{b}_{k_{b}}\vert\psi\rangle_{1,2}
\end{eqnarray} 
It is not difficult to evaluate the last line of Eq.\ref{Nor} which follows as
\begin{eqnarray}\label{part}
\langle\psi\vert\hat{b}^{\dagger}_{k'_{b}}\hat{a}^{\dagger}_{k'_{a}}\hat{a}_{k_{a}}\hat{b}_{k_{b}}\vert\psi\rangle_{1,2} &=& |N|^{2}\epsilon^{2}\\ && \nonumber \times \Phi(k_{a},k_{b}) \Phi^{*}(k'_{a},k'_{b})
\end{eqnarray}
Substituting Eq.\ref{part} in Eq.\ref{Nor}, intensity intensity correlation function simplifies as
\begin{eqnarray}
\langle I_{a}I_{b}\rangle &= |N|^{2}\epsilon^{2} \\ & \nonumber \times\iint d k_{a}d k_{b}g(\rho_{a},k_{a})g(\rho_{b},k_{b})\Phi(k_{a},k_{b})\\ & \nonumber \times \iint d k'_{a}d k'_{b}g^{*}(\rho_{a},k'_{a})g^{*}(\rho_{b},k'_{b})\Phi^{*}(k'_{a},k'_{b}) 
\end{eqnarray}
The double integrals in the second and third line of the above equation are complex conjugate to each other. Therefore, the intensity intensity correlation can be put in following compact form
\begin{eqnarray}\label{CFCF}
\langle I_{a}I_{b}\rangle &=& |N|^{2}\epsilon^{2} \\ && \nonumber \times\abs{\iint d k_{a}d k_{b}g(\rho_{a},k_{a})g(\rho_{b},k_{b})\Phi(k_{a},k_{b})}^{2}
\end{eqnarray}
Eq.\ref{CFIa}, Eq.\ref{CFIb}, Eq.\ref{CFISa}, Eq.\ref{CFISb} and Eq.\ref{CFCF} are the principal equations of the main text.
\subsection{Photon number correlation and statistics}
It can be easily checked that the calculated mean number of photon, photon number variance and covariance of bi-photon state in Eq.\ref{SPDC1}, using the prescription described in Section \ref{section3}, match exactly with the photon statistics of truncated two mode squeezed vacuum state, $\vert \Psi\rangle_{T}$, in the photon number basis up to single photon of the form
\begin{equation}
\vert \Psi\rangle_{T}=\left(\frac{1}{\sqrt{1+\epsilon}}\right)\vert 0,0\rangle + \left(\frac{\epsilon}{\sqrt{1+\epsilon}}\right)\vert 1,1\rangle.  
\end{equation}
It is paramount to mention that normal ordering of photon creation and annihilation operators are not used in the evaluation of photon statistics at the detection plane but still it provides correct estimates of the quantities, which is indeed novel and validates the work.
\bibliography{library.bib}
\end{document}